\documentclass[aps,pra,twocolumn,amssymb,amsmath,amsfonts,showkeys,nofootinbib,floatfix,superscriptaddress,longbibliography]{revtex4-2}

\usepackage[english]{babel}
\usepackage{amsthm}
\usepackage[toc,page]{appendix}
\usepackage[colorlinks=true,citecolor=blue,linkcolor=magenta]{hyperref}
\usepackage{bbm}
\usepackage{graphicx}
\usepackage{stackengine,xcolor}
\usepackage{tcolorbox}
\usepackage{nicematrix}
\usepackage{cleveref}
\usepackage{mathtools}
\usepackage{quantikz}
\usepackage{adjustbox}
\usepackage{mathrsfs}  
\usepackage{enumerate}
\newcommand{\poly}{\operatorname{poly}}

\newcommand{\supp}{\operatorname{supp}}

\newcommand{\SO}{\mathbb{SO}}

\newcommand{\PIN}{\mathbb{PIN}}
\newcommand{\SPIN}{\mathbb{SPIN}}

\newcommand{\va}{\vec{a}}
\newcommand{\vb}{\vec{b}}

\renewcommand{\vec}[1]{\boldsymbol{#1}}

\newcommand{\id}{\openone}

\newcommand{\CC}{\mathcal{C}}

\newcommand{\MC}{\mathcal{M}}

\newcommand{\OC}{\mathcal{O}}
\newcommand{\PC}{\mathcal{P}}

\newcommand{\ZC}{\mathcal{Z}}

\newcommand{\UBB}{\mathbb{U}}

\newcommand{\SPBB}{\mathbb{SP}}
\newcommand{\OBB}{\mathbb{O}}
\newcommand{\ZBB}{\mathbb{Z}}

\newtheorem{theorem}{Theorem}

\newtheorem{lemma}{Lemma}
\newtheorem{corollary}{Corollary}

\newtheorem{proposition}{Proposition}

\newtheorem{definition}{Definition}

\begin{document}

\title{A complete characterization of fermionic Gaussian unitaries in the Clifford hierarchy}

\author{Berta Casas}
\affiliation{Information Sciences, Los Alamos National Laboratory, Los Alamos, NM 87545, USA}

\author{Paolo Braccia}
\affiliation{IBM Research}

\author{Diego Garc\'ia-Mart\'in}
\affiliation{Department for Quantum Information and Computation at Kepler (QUICK),  Johannes Kepler University, Linz, Austria}

\begin{abstract}
    The Clifford hierarchy is fundamentally connected to fault-tolerant quantum computation. Yet, its full characterization remains elusive. Here, we study the fermionic Gaussian unitaries in the hierarchy and completely characterize them in terms of a normal form. Specifically, we prove that a fermionic Gaussian unitary $U$ belongs to the $k$-th level of the hierarchy if and only if it can be written as $U = C_L D\, C_R$, where $C_L$ and $C_R$ are matchgate-Clifford  and $D$ is a tensor product of single-qubit $R^z$ rotations with dyadic angles $m \pi/2^{k-1}$, for $m\in\mathbb{Z}$. Hence, we show that every such gate is semi-Clifford. In addition, we provide a normal form for the particle-preserving subset of these unitaries. Lastly, we devise an efficient membership test that, given a sufficiently precise Majorana transfer matrix, either certifies non-membership in a hierarchy level or returns a compatible Gaussian unitary in that level. 
\end{abstract}

\maketitle

\section{Introduction}

Realizing  quantum computing at scale will necessarily require fault tolerance. Indeed, quantum systems and operations are highly sensitive to external unwanted interactions, which produce errors that can quickly accumulate and destroy information processing in the device~\cite{nielsen2000quantum}. Error correction is thus crucial and has accordingly become a very active area of research~\cite{terhal2015quantum,spencer2026quantum}.

Naturally, it is desirable that logical gates in an error-correcting code are implemented in a way that is as straightforward as possible. A prime example of such simple fault-tolerant implementations is provided by transversal gates, which are supported by many quantum error-correcting codes, including certain stabilizer codes~\cite{gottesman1998theory}. 
For transversal gates, the logical operation is achieved by independently applying physical gates that act on at most one qubit per code block (for example, applying single-qubit gates to all physical qubits encoding a logical one yields the logical single-qubit gate). Unfortunately, it is well understood that there cannot exist an error-correcting code capable of detecting single-qubit errors in which all unitaries in a universal gate set can be performed transversally, a result known as the Eastin-Knill theorem~\cite{eastin2009restrictions}. 

This difficulty motivated the introduction of gate teleportation as a means to overcome the complicated implementation of non-transversal gates in stabilizer codes~\cite{gottesman1999demonstrating}. In particular, since there exist stabilizer codes for which a generating set for the Clifford group (namely, the Hadamard, $S$ and CNOT gates) can be performed transversally~\cite{steane1996error,gottesman1998theory}, one would like to have a relatively straightforward protocol to realize, in a fault-tolerant manner, non-Clifford unitaries such as the $T$ gate. The idea is to separately prepare a high-fidelity quantum state, known as a magic state. This can be done  using many low-quality copies in a magic-state distillation process~\cite{bravyi2005universal}, or gradually increasing the fidelity of a single noisy state using magic-state cultivation~\cite{gidney2024magic, chen2026efficient}. The magic state is then used in a gate-teleportation protocol known as magic-state injection, which, upon measurement, implements the desired unitary $U$ on the target state, up to a correction given by the (adjoint) action of $U$ on Pauli operators.  
Hence, the gate's action on Paulis is fundamentally linked to the complexity of the teleportation protocol.

\begin{figure*}[t]
    \centering
    \includegraphics[width=.75\linewidth]{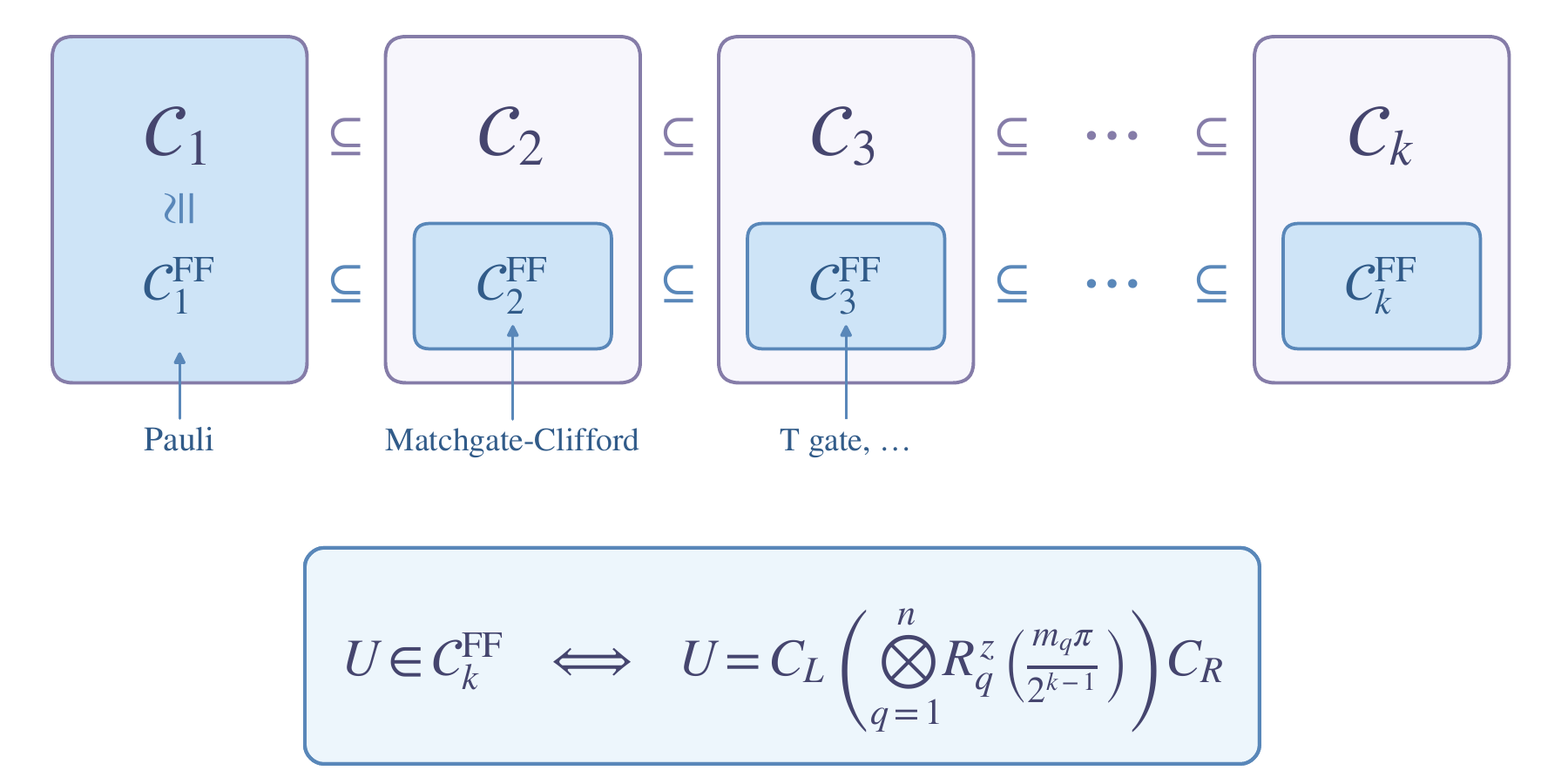}
    \caption{{\bf Overview of our results.} We study the set of fermionic Gaussian unitaries, $\CC_k^{\rm FF}$, inside each level $\CC_k$ of the Clifford hierarchy. We completely characterize these unitaries in terms of the normal form shown in the blue box, as per Theorem~\ref{th:fermionic-hierarchy}.}
    \label{fig:Fig1}
\end{figure*}

The Clifford hierarchy  was introduced in Ref.~\cite{gottesman1999demonstrating} precisely to capture this complexity. It is a nested sequence of sets of gates, where each hierarchy level $\CC_k$ is defined by its action on Pauli operators.\footnote{We consider  the Clifford hierarchy on qubit systems, but the definition can be readily extended to qudits.} The first level is the Pauli group, and gates in $\CC_k$ map Paulis to unitaries in $\CC_{k-1}$ under conjugation. The second level is therefore the Clifford group (up to global phases), and gates in the third level, such as the $T$ or Toffoli gates, can be implemented fault-tolerantly using magic-state injection and Clifford corrections. More generally, given access to appropriate magic states, every gate in the Clifford hierarchy can be implemented fault-tolerantly using only magic-state injection and Clifford corrections~\cite{zhou2000methodology}. This follows from the hierarchical structure, which can be exploited to design a recursive protocol where at each step a magic state associated to a unitary from the previous hierarchy level is consumed.

Understanding which unitaries lie in each $\CC_k$ would thus allow us to probe the limits of their fault-tolerant implementation via  magic-state injection. The problem has attracted considerable attention and witnessed significant recent progress~\cite{zeng2008semi,beigi2010c3,cui2017diagonal,rengaswamy2019unifying,pllaha2020weyl,hu2021climbing,anderson2024groups,anderson2024controlled,bu2025quantum,xu2026controlled,he2026characterization,teixeira2026deep,marcus2026generalized,de2026generalised,wang2026clifford,bastioni2026climbing,aftab2026cohomological,qi2026semi}, but has nevertheless  proven to be  challenging, perhaps due to the lack of group structure of $\CC_k$ for $k\geq3$. Mechanisms to move through the hierarchy, such as adding a control to a gate or halving a rotation angle, are known~\cite{hu2021climbing,anderson2024controlled,xu2026controlled,bastioni2026climbing}. Likewise, complete characterizations for one and two qubits have been achieved~\cite{zeng2008semi,de2025clifford}, together with partial results for specific hierarchy levels and qubit numbers~\cite{beigi2010c3,pllaha2020weyl}. Some families of gates inside the hierarchy, such as diagonal unitaries~\cite{cui2017diagonal}, have also been studied. And very recently, an outstanding conjecture~\cite{zeng2008semi} regarding the generalized semi-Clifford structure of the Clifford hierarchy was disproved~\cite{de2026generalised,marcus2026generalized} (see Section~\ref{sec:preliminaries}).

In this work, we contribute to this body of knowledge on the characterization of the Clifford hierarchy by focusing on fermionic Gaussian unitaries (also known as free-fermionic or matchgate unitaries)~\cite{valiant2001quantum,jozsa2008matchgates}. Our main result is a normal form that completely identifies all such unitaries within the hierarchy~\footnote{We stress that these unitaries should not be confused with those in the matchgate hierarchy of Refs.~\cite{cudby2024learning} and~\cite{bampounis2024matchgate}, whose second level is already the full group of fermionic Gaussian unitaries.}, as shown schematically in Fig.~\ref{fig:Fig1}. In particular, we prove that a fermionic Gaussian unitary $U$ belongs to the $k$-th level of the hierarchy if and only if it can be written as $U = C_L D\, C_R$, where $C_L$ and $C_R$ are matchgate-Clifford  and $D$ is a tensor product of single-qubit $R^z$ rotations with dyadic angles $m \pi/2^{k-1}$, for $m\in\mathbb{Z}$. This automatically implies that all such unitaries are semi-Clifford and  can therefore be implemented fault-tolerantly via simpler gate-teleportation protocols~\cite{zeng2008semi}. In addition, we obtain a normal form for the subset of particle-preserving fermionic Gaussian unitaries in the hierarchy. In this case, the central block consists of disjoint single-qubit $R^z$ and two-qubit $R^{xy-yx}$ rotations with dyadic angles, dressed with particle-preserving matchgate-Clifford unitaries.

Finally, we present an efficient membership test that, given a level $k$ and a sufficiently precise approximation to the Majorana transfer matrix of an $n$-mode fermionic Gaussian unitary $U$, either certifies $U\notin\CC_k$ or returns a Gaussian unitary in $\CC_k$ whose Majorana transfer matrix is within $\OC(2^{-k})$ distance of the true one in the entrywise maximum norm. The procedure runs in $\poly(n,k)$ time and recovers the original unitary (up to a global phase) whenever $U$ actually belongs to $\CC_k$.

Overall, our results contribute to expand our understanding of one of the most fundamental structures in fault-tolerant quantum computation.

\section{Preliminaries}
\label{sec:preliminaries}

We here review the basic concepts and definitions used throughout this work.

We begin with the Pauli group $\mathcal P_n$ on $n$ qubits, which is defined as 
\begin{equation}
    \mathcal P_n =\Big\langle\{\id,X,Y,Z\}^{\otimes n}\Big\rangle\,,
\end{equation}
where $\id$ is the single-qubit identity, $X$, $Y$, and $Z$ are the single-qubit Pauli matrices, and $\langle \cdot \rangle$ denotes the closure under the matrix product. Its center is $\ZC(\PC_n)=\{\pm\id,\pm i\id\}$.

The Clifford group is the normalizer of the Pauli group in the unitary group $\mathbb U(2^n)$,
\begin{equation}\label{eq:Cliffor_group}
    \mathrm{Cliff}_n  = \left\{ U\in \mathbb U(2^n)  \;\middle|\;
    U\mathcal P_n U^\dagger=\mathcal P_n \right\}\,.
\end{equation}

That is, the elements of the Clifford group are unitaries that map Pauli operators to Pauli operators under conjugation. Usually, the Clifford group is considered modulo global phases, such that it is finite and generated by the single-qubit Hadamard and phase gates, together with the two-qubit $\mathrm{CNOT}$ gate between arbitrary qubit pairs~\cite{nielsen2000quantum}. 

Although Clifford circuits can generate highly entangled states, they can be efficiently simulated classically according to the Gottesman-Knill theorem~\cite{gottesman1998heisenberg}. Supplementing them with the $T$ gate gives a universal gate set for quantum computation~\cite{boykin2000new}.

\subsection{The Clifford hierarchy}
The Clifford hierarchy classifies unitaries according to their action on Pauli operators under conjugation. Its first level is the Pauli group, i.e., $\mathcal C_1 =  \mathcal P_n $, and its $k$-th level (for $k>1$) is defined as 
\begin{equation}
    \mathcal C_{k}  = \left\{ U\in \mathbb U(2^n)
    \;\middle|\; UPU^\dagger\in\mathcal C_{k-1}\,,
    \;\; \forall P\in\mathcal P_n
    \right\}\,.
    \label{eq:clifford_hierarchy}
\end{equation}

Hence, it is easy to see that the second level is precisely the Clifford group (recall Eq.~\eqref{eq:Cliffor_group}). The third level contains non-Clifford gates such as the $T$ and Toffoli gates, which map Pauli operators to Clifford unitaries under conjugation. 

The hierarchy is a nested sequence of sets of gates (see Fig.~\ref{fig:Fig1}), 
\begin{equation} \label{eq:nested-hierarchy}
    \mathcal C_1\subseteq\mathcal C_2
    \subseteq\mathcal C_3\subseteq\cdots\,,
\end{equation}
which readily follows by induction from its definition. Moreover, every level $\CC_k$ for $k>1$ is preserved by right and left multiplication by  elements of the Clifford group, i.e.,
\begin{equation} \label{eq:Clifford-invariance}
    C \CC_k C' \subseteq \CC_k\qquad \forall\, C,C' \in \mathrm{Cliff}_n \,.
\end{equation}
Except for the first two levels, $\mathcal C_k$ is generally not a group, since it is not closed under multiplication or inverses. Regarding its structure, it was conjectured in Ref.~\cite{zeng2008semi} that every gate in the Clifford hierarchy is generalized semi-Clifford, and we recall that a generalized semi-Clifford unitary $U$ is such that it can be written as $U=C \Pi D C'$. Here,  $C,C'\in \mathrm{Cliff}_n$, $\Pi$ is a permutation matrix and $D$ is diagonal (in the computational basis). In addition, a gate is called semi-Clifford if it admits such a decomposition with $\Pi=\id^{\otimes n}$. However, this conjecture only holds up to level four~\cite{marcus2026generalized}, as it was proven that there exist non generalized semi-Clifford gates in the fifth level~\cite{de2026generalised}.

The importance of the Clifford hierarchy stems from its applications in fault-tolerant quantum computation, particularly in gate teleportation~\cite{gottesman1999demonstrating}. As explained before, certain logical gates (typically non-Clifford operations) cannot be implemented transversally in a given quantum error-correcting code~\cite{eastin2009restrictions}. Applying these gates directly to a logical state in a quantum computation may therefore introduce errors that are difficult to correct. To avoid it, we can prepare a high-fidelity resource state in a different register, for instance through magic-state distillation or cultivation~\cite{bravyi2005universal, gidney2024magic, chen2026efficient}, and subsequently use gate teleportation to implement the desired operation on the logical state. 

In standard quantum teleportation, the output state is $P|\psi\rangle$, where $P\in\mathcal P_n$ is determined by the Bell-basis measurement outcome. 
The teleported state $|\psi\rangle$ can therefore be recovered by applying the corresponding Pauli correction. When teleporting a unitary operation $U$ instead, using an appropriate resource state, the output takes the form
\begin{equation}
    UP|\psi\rangle = \left(UPU^\dagger\right)U|\psi\rangle\,.
\end{equation}
Since $U|\psi\rangle$ is the desired state, the unwanted byproduct is $UPU^\dagger$, which can be corrected by applying $UP^\dagger U^\dagger$. 
The Clifford hierarchy naturally characterizes the complexity of these corrections, because if $U\in\mathcal C_k$, then $UP^\dagger U^\dagger\in\mathcal C_{k-1}$ for every Pauli byproduct $P$. In particular, gates in the third level $\CC_3$ (such as the $T$ gate) can be implemented through gate teleportation using only Clifford corrections. More generally, gates belonging to higher levels of the hierarchy may require corrections from higher levels, leading to more complex correction procedures.

Membership in the Clifford hierarchy has also been studied from an algorithmic perspective. The recursive definition provides an exact membership procedure for testing whether a given unitary belongs to $\CC_k$. This procedure has an upper bound of $2n4^{n(k-3)}$ Clifford-membership calls for $k\geq 3$~\cite{anderson2024groups}. While this procedure is exponential in the number of qubits, more efficient characterizations are known for special families.  These include diagonal gates~\cite{cui2017diagonal}, semi-Clifford gates~\cite{zeng2008semi} and single-qubit and single prime-qudit gates~\cite{de2025clifford}. In the black-box setting, learning algorithms have been developed for unitaries promised to belong to the Clifford hierarchy~\cite{low2009learning}. More recently, approximate black-box testing has been achieved for the third level~\cite{bao2026clifford}.

\subsection{Fermionic Gaussian unitaries}

Let $c_1,\ldots,c_{2n}$ be Majorana operators on $n$ fermionic modes~\cite{knill2001fermionic}, satisfying
\begin{equation}
    \{c_j,c_k\}=2\delta_{jk}\id\,,
    \qquad
    c_j^\dagger=c_j\,.
\end{equation}
Under the Jordan-Wigner transformation that identifies the Hilbert spaces of fermions and qubits, Majoranas are mapped to Pauli strings according to
\begin{equation}
    c_{2q-1}=Z_1\cdots Z_{q-1}X_q\,,
    \quad
    c_{2q}=Z_1\cdots Z_{q-1}Y_q\,,
\end{equation}
where subindices in  Pauli operators indicate the qubits acted upon, and identity operators on the remaining qubits are implicit.  

Majorana operators generate a group $\MC_n$ under multiplication, which in Jordan-Wigner form is
\begin{equation}
    \mathcal{M}_n \cong \Big\langle\{iZ_q\}_{q=1}^n,\,\{X_q,Y_q\}_{q\ \mathrm{odd}},\,\{iX_q,iY_q\}_{q\ \mathrm{even}} \Big\rangle\,.
\end{equation}
This group is a subgroup of $\PC_n$, and its center is $\ZC(\MC_n)=\{\pm \id\}$. Disregarding global phases, it contains all Pauli strings. More specifically, taking the quotient of both $\PC_n$ and $\MC_n$ with their respective centers yields isomorphic groups,
\begin{equation} \label{eq:Pauli-Majorana-iso}
    \PC_n / \ZC(\PC_n) \cong \MC_n / \ZC(\MC_n)\,.
\end{equation}

Fermionic Gaussian unitaries are generated by Hamiltonians that are quadratic in the Majorana operators, i.e., free-fermionic Hamiltonians. These unitaries preserve the fermionic parity operator $(-i)^n c_1\cdots c_{2n}$ (equivalently, $Z^{\otimes n}$ in the qubit picture). In particular, a general parity-preserving Gaussian unitary can be written as
\begin{equation}\label{eq:quadratic_unitaries}
    U=\exp\left(
    \frac{1}{4}\sum_{j,k=1}^{2n}A_{jk}c_jc_k
    \right)\,,
\end{equation}
with $A$ a real antisymmetric matrix. These unitaries act linearly on the Majoranas under conjugation,
\begin{equation} \label{eq:SO-action}
    U c_j U^\dagger = \sum_{k=1}^{2n}R(U)_{kj}c_k\,,
\end{equation}
where $R(U)\in\SO(2n)$ is the Majorana transfer matrix and provides an efficient representation of parity-preserving Gaussian unitaries in terms of $2n\times2n$ special orthogonal matrices. 
In Eq.~\eqref{eq:SO-action}, the unitaries $U$ realize the spinor representation of the group $\SPIN(2n)$, which is the double cover of $\SO(2n)$.

If we include an additional generator, namely  $c_1$, we obtain the group of generalized fermionic Gaussian unitaries. These contain parity-reversing transformations (in addition to parity-preserving ones), with Majorana transfer matrices implementing Bogoliubov transformations in the orthogonal group $\mathbb O(2n)$. 
To see this, consider conjugation by a single Majorana operator $c_j$, which leaves $c_j$ invariant while changing the sign of all other Majorana operators. 
The ensuing Majorana transfer matrix is a reflection, an orthogonal transformation with determinant $-1$. Since any orthogonal matrix $Q\in\mathbb{O}(2n)$ with $\det(Q)=-1$ can be written as $Q' \left(Q'\right)^{-1} Q$, where $Q'\in\mathbb{O}(2n)$ with $\det(Q')=-1$, it follows that $\left(Q'\right)^{-1} Q\in\mathbb{SO}(2n)$ and therefore a single fixed $Q'$ suffices to generate $\mathbb{O}(2n)$ from $\mathbb{SO}(2n)$. Consequently, generalized Gaussian unitaries form the spinor representation of $\PIN_+(2n)$, which is a double cover of $\mathbb O(2n)$.

Under the Jordan-Wigner transformation, these unitaries can be realized as  (generalized) matchgate circuits~\cite{knill2001fermionic}, and we denote the set of all such circuits by $U_{\PIN_+(2n)}$. They are generated by  rotations between pairs of contiguous Majorana operators,
\begin{equation}
    G_{j,j+1}(\theta) := \exp\left(\frac{\theta}{2}c_jc_{j+1}\right)\,,
\end{equation}
as well as $c_1$.
The action of these Givens rotations is
\begin{equation} \label{eq:Givens}
    \begin{aligned}
        G_{j,j+1}(\theta)c_jG_{j,j+1}^\dagger(\theta) &=\cos\theta\,c_j-\sin\theta\,c_{j+1}\,,\\
        G_{j,j+1}(\theta)c_{j+1}G_{j,j+1}^\dagger(\theta) &=\sin\theta\,c_j+\cos\theta\,c_{j+1}\,,
    \end{aligned}
\end{equation}
while all other Majorana operators remain unchanged. In particular, the Jordan-Wigner mapping gives the generators
\begin{equation}\label{eq:generators}
\begin{aligned}
    G_{2q-1,2q}(\theta)  &= \exp\left(i\frac{\theta}{2}Z_q\right) := R_q^z(\theta)\,, \\
     G_{2q,2q+1}(\theta)  &= \exp\left(i\frac{\theta}{2}X_qX_{q+1}\right) := R_{q,q+1}^{xx}(\theta)\,,
       \end{aligned}
\end{equation}
together with the parity-reversing single-qubit Pauli $X_1$.

An important subgroup of fermionic Gaussian unitaries is that of particle-preserving transformations. In addition to fermionic parity (i.e., whether the number of particles is even or odd), these unitaries preserve the total particle number, given by $\frac{1}{2}\sum_{q=1}^n (\id -Z_q)$. They are generated by $R^z$ rotations on every qubit, together with nearest-neighbor gates
\begin{equation}
    R_{q,q+1}^{xy-yx}(\theta) := \exp\left(i\frac{\theta}{2}(X_qY_{q+1} - Y_q X_{q+1})\right)\,.
\end{equation}
Their Majorana transfer matrix is symplectic, i.e., it satisfies $R(U) \Omega R(U)^T =\Omega$, with $\Omega=\id_n \otimes iY$ and $\id_n$ the $n\times n$ identity matrix. Therefore, these matrices realize a representation of the group $\UBB(n)\cong \SO(2n)\cap \SPBB(2n)$.

Finally, a Gaussian unitary is also a Clifford operation if and only if its Majorana transfer matrix is a signed permutation matrix~\cite{wan2022matchgate}. Such operations map each Majorana operator to another Majorana (up to a sign) under conjugation, and they form the generalized matchgate-Clifford group. This group is important in randomized fermionic protocols (such as fermionic classical shadows~\cite{zhao2021fermionic}), because it forms a matchgate $3$-design~\cite{wan2022matchgate}. It also plays an important role in matchgate synthesis~\cite{casas2025matchgate}, and its optimal compilation can be solved in polynomial time for the generators in Eq.~\eqref{eq:generators} with angles $\theta=\pm\pi/2$~\cite{casas2026complexity}. As we will see, it will also play a central role in the characterization of the free-fermionic unitaries in the Clifford hierarchy.

\section{The free-fermionic Clifford hierarchy}

We now turn our attention to those elements of the Clifford hierarchy that belong to the group of generalized fermionic Gaussian unitaries, and define the free-fermionic Clifford hierarchy as follows.

\begin{definition} For $k\geq1$ and $n$ qubits, the $k$-th level of the free-fermionic Clifford hierarchy, $\CC_k^{\rm FF}$, is
\begin{equation}
    \CC_k^{\rm FF} = \CC_k\; \cap \;U_{\PIN_+(2n)}\,.
\end{equation}

\end{definition}

That is, $\CC_k^{\rm FF}$ consists of the unitaries in the $k$-th level of the Clifford hierarchy which are also generalized matchgates. 
The first level of the hierarchy is the Majorana group $\MC_n$, which is identified with the Pauli group $\PC_n$ under the Jordan-Wigner transformation (up to phases, recall Eq.~\eqref{eq:Pauli-Majorana-iso}). The second level is the intersection of the Clifford and generalized matchgate groups.  Higher levels  are the restriction of the Clifford hierarchy to generalized matchgate unitaries.

We now completely characterize all levels $\CC_k^{\rm FF}$. Specifically, we prove the following theorem in Appendix~\ref{app:hierarchy-characterization}.

\begin{theorem} \label{th:fermionic-hierarchy}
    A generalized matchgate unitary $U$ belongs to $\CC_k^{\rm FF}$, for $k\geq 2$, if and only if  there exist generalized matchgate-Clifford unitaries $C_R$ and $C_L$ such that 
    \begin{equation} \label{eq:hierarchy-unitaries}
        U = C_L \left(\bigotimes_{q=1}^n R^z_q\left(\frac{m_q \pi}{2^{k-1}}\right) \right) C_R\,,
    \end{equation}
    with $m_q\in\mathbb{Z}$. 
\end{theorem}
This theorem fully specifies the set of fermionic Gaussian unitaries that lie inside the Clifford hierarchy, as shown schematically in Fig.~\ref{fig:Fig1}. The proof exploits the geometric interpretation of unitary linear combinations of Majorana operators as Householder reflections (see Appendix~\ref{ap:householder_reflection}), to constrain the form of the orthogonal matrices from $\OBB(2n)$ associated with unitaries in the hierarchy. This leads to the block-diagonal structure that underlies the normal form in Eq.~\eqref{eq:hierarchy-unitaries}, up to left and right permutations.

Interestingly, the unitaries in $\CC_k^{\rm FF}$ are relatively simple, as they can be exactly decomposed into a tensor product of single-qubit rotations with dyadic angles, dressed with matchgate-Clifford operations. We remark that all these gates were previously known to be in the Clifford hierarchy~\cite{cui2017diagonal}. However, Theorem~\ref{th:fermionic-hierarchy} establishes that no other fermionic Gaussian unitary can belong to $\CC_k$. Moreover, the free-fermionic Clifford hierarchy is closed under inversion at every level, a property that does not generally hold for the
Clifford hierarchy.

Another important comment regarding the normal form in Theorem~\ref{th:fermionic-hierarchy} is that if we are interested in unitaries that are parity-preserving (i.e., unitaries implementing actual fermionic transformations), then we simply need to impose that both $C_L$ and $C_R$ are parity-preserving. To see this, notice that if $U$ preserves parity, then either both $C_L$ and $C_R$ are parity-preserving or both are parity-reversing (since $R^z$ rotations preserve it). In the latter case, using that $X_1^2=\id$, we can write 
\begin{equation}
    U=C_L X_1 X_1 D X_1 X_1 C_R = C_L' X_1 D X_1 C_R'\,,
\end{equation}
where $C_L'$ and $C_R'$ are now both parity-preserving matchgate-Cliffords. Furthermore, 
\begin{equation}
    X_1 R^z_1(\theta) X_1 = R^z_1(-\theta)\,,
\end{equation}
from which the statement follows.

\medskip

Next, we present some corollaries that readily follow from our main result.
\begin{corollary}\label{col:membership_k}
    For $k\geq 3$, if at least one $m_q$ is odd in Eq.~\eqref{eq:hierarchy-unitaries}, then $k$ is the lowest level in $\CC_k^{\rm FF}$ to which $U$ belongs, i.e.,
     \begin{equation}
        U\in\CC_k^{\rm FF}
        \setminus\CC_{k-1}^{\rm FF}\,.
    \end{equation}
\end{corollary}
\begin{proof}
    Immediate from Eq.~\eqref{eq:hierarchy-unitaries}.
\end{proof}
In other words, if at least one rotation angle is an odd integer times $\pi/2^{k-1}$ (so that there is no cancellation in the denominator), then $U\in \CC_k^{\rm FF}$ but $U\notin\CC_{k-1}^{\rm FF}$. 

The normal form also determines that all fermionic Gaussian unitaries in the hierarchy are semi-Clifford.
\begin{corollary}
    All unitaries in the free-fermionic Clifford hierarchy are semi-Clifford.
\end{corollary}

\begin{proof}
    Immediate from Eq.~\eqref{eq:hierarchy-unitaries}, as $R^z$ rotations are diagonal gates and semi-Clifford unitaries can be expressed as $C D C'$, where $C,C'$ are Cliffords and $D$ is a diagonal unitary.
\end{proof}

Therefore, the semi-Clifford structure can be exploited to design simpler gate teleportation protocols for all gates in $\CC_k^{\rm FF}$, as shown in Ref.~\cite{zeng2008semi}.

Another interesting consequence of Theorem~\ref{th:fermionic-hierarchy} is that it provides upper bounds on the $T$-count and $T$-depth required for the exact synthesis of unitaries in the third level $\CC_3^{\rm FF}$, as summarized in the following corollary.

\begin{corollary}
    Every unitary in $\CC_3^{\rm FF}$ has an exact Clifford+$T$ implementation (up to a phase) with $T$-count at most $n$ and $T$-depth at most $1$, without ancillas.
\end{corollary}
\begin{proof}
    Immediate from Eq.~\eqref{eq:hierarchy-unitaries}, since an $R^z(-\pi/4)$ rotation is precisely a $T$ gate up to a global phase.
\end{proof}
These bounds are specific to the free-fermionic subset and do not extend to the full Clifford hierarchy. For instance, the Toffoli gate, $\mathrm{CCX}\in\mathcal C_3$, requires seven $T$ gates~\cite{gosset2013algorithm}.

We next focus on unitaries that preserve the particle number in the free-fermionic Clifford hierarchy. Here, contrary to the parity preservation case, we cannot obtain a normal form for all such unitaries by simply replacing $C_L$ and $C_R$ in Theorem~\ref{th:fermionic-hierarchy} with particle-preserving matchgate-Clifford unitaries. We can nevertheless obtain a general normal form by imposing the additional symplectic structure of the Majorana transfer matrix, as shown in Appendix~\ref{ap:particle-preserving} and stated in the following theorem.

\begin{theorem} \label{th:particle-preserving}
A particle-preserving matchgate unitary $U$ belongs to $\mathcal{C}_k^{\mathrm{FF}}$, for $k \geq 2$, if and only if there exist particle-preserving matchgate-Clifford unitaries $C_L^{\mathrm{PP}}$ and $C_R^{\mathrm{PP}}$ such that
\begin{equation*}
    U = C_L^{\mathrm{PP}}
    \left(
        \bigotimes_{q=1}^{r}
        R_{2q-1,2q}^{xy-yx}\left(\frac{m_q\pi}{2^{k-1}}\right)
        \bigotimes_{q=2r+1}^{n}
        R_q^z\left(\frac{m_q\pi}{2^{k-1}}\right)
    \right)
    C_R^{\mathrm{PP}},
\end{equation*}
with $m_q \in \mathbb{Z}$ and $0 \leq r \leq \lfloor n/2 \rfloor$.
\end{theorem}

Again, we find a relatively straightforward structure, with a central block of disjoint $R^{xy-yx}$ and $R^z$ rotations, dressed with particle-preserving matchgate-Cliffords that permute the Majorana operators (up to signs) while keeping together pairs associated with the same fermionic mode.

To conclude, we show that membership in the free-fermionic Clifford hierarchy can be efficiently tested for, even when the Majorana transfer matrix of $U$ is not provided exactly, e.g., because it is stored in finite precision or because it has been reconstructed from an experiment.

\begin{proposition}\label{prop:noisy_membership}
Let $Q\in\OBB(2n)$ be the Majorana transfer matrix of a generalized fermionic Gaussian unitary $U$, and suppose that we are given an approximation $\widetilde Q$ satisfying $\|\widetilde Q-Q\|_{\max}\leq\varepsilon$, where $\|A\|_{\max}=\max_{ij}|A_{ij}|$. For $k\geq2$, let
\begin{equation}\label{eq:noisy-precision}
    \varepsilon<\frac{1}{\sqrt{2}}\sin\frac{\pi}{2^k}\,.
\end{equation}
Then, in $\poly(n,k)$ time, we can either certify that $U\notin\CC_k^{\rm FF}$ or return the transfer matrix $Q^*$ of a unitary in $\CC_k^{\rm FF}$ satisfying $\|Q-Q^*\|_{\max}\leq2\varepsilon$. If $U\in\CC_k^{\rm FF}$, the procedure returns $Q^*=Q$.
\end{proposition}

We prove Proposition~\ref{prop:noisy_membership} in Appendix~\ref{ap:noisy_membership}. The main idea is to exploit the structure of the normal form in Theorem~\ref{th:fermionic-hierarchy}, i.e., the fact that the transfer matrix of a unitary in $\CC_k^{\rm FF}$ is a direct sum of $1\times1$ and $2\times2$ blocks, up to signed permutations of the rows and columns, and that the angles associated with the latter blocks are integer multiples of $\pi/2^{k-1}$ (see Appendix~\ref{app:hierarchy-characterization}).

In particular, consider the case where the entries of the transfer matrix $R(U)$ are known to $K$ bits of absolute precision, i.e., $\varepsilon=2^{-K}$ (notice that for $\varepsilon=0$, the procedure amounts to an exact membership test). Then, for $K\geq2$, Eq.~\eqref{eq:noisy-precision} holds for all $k\leq K+1$, independently of $n$. Thus, if $U\in\CC_{K+1}^{\rm FF}$, we can recover $R(U)$ exactly and identify its lowest hierarchy level from its normal form. 

Finally, we stress that, while the above procedure can certify non-membership in a given level of the hierarchy, it cannot in general certify exact membership from finite-precision data alone. This is because an arbitrarily small perturbation of a dyadic rotation angle can yield a unitary outside the hierarchy. In particular, the precision bound in Eq.~\eqref{eq:noisy-precision} guarantees that at most one transfer matrix in the $k$-th level is compatible with the provided data, but not that the true transfer matrix belongs to that level.

\section{Outlook}
 The group of fermionic Gaussian unitaries is physically well motivated and thus ubiquitous in quantum simulation primitives~\cite{kivlichan2018quantum,kokcu2021fixed}. Hence, understanding its interplay with the Clifford hierarchy constitutes a natural step towards the development of resource-efficient fault-tolerant quantum simulation algorithms.   
 
 In this work, we take a step forward by fully specifying its intersection with the Clifford hierarchy, for every level of the hierarchy and any number of qubits. In particular, we derive explicit normal forms for the corresponding unitaries, which in turn enable us to efficiently test membership in a given level.

More broadly, restricting the unitaries in the Clifford hierarchy to respect certain physical or algebraic constraints (as we did here) can greatly simplify the task of uncovering their structure~\cite{cui2017diagonal}, providing valuable insights and offering promising future research directions. Indeed, exploring the connection with other physically motivated families of unitaries, such as those respecting particular symmetries, may help identify  general principles governing the hierarchy, bringing us closer to the notably difficult problem of its complete characterization.

\section*{Acknowledgments}

We thank Richard K\"ueng for valuable suggestions on this project. We also thank Filipa C. R. Peres for bringing the matchgate hierarchy of Refs.~\cite{cudby2024learning} and~\cite{bampounis2024matchgate} to our attention. B.C. acknowledges support by the Laboratory Directed Research and Development (LDRD) program of Los Alamos National Laboratory (LANL) under project number 20260043DR as well as through LANL’s ASC Beyond Moore’s Law project. D.G.M. acknowledges financial support from the ERC via the Starting grant q-shadows (101117138) and from the Austrian Science Fund (FWF) via the SFB BeyondC (10.55776/FG7).

\section*{AI usage disclosure}

 We acknowledge the technical assistance of ChatGPT 5.6 and Claude Opus 5.5 in the proof of Theorem~\ref{th:fermionic-hierarchy}.
 In addition, Claude and/or GPT models were used to produce Figure~\ref{fig:Fig1}, as well as revising and formatting LaTeX text for clarity and consistency. All scientific framing (including the original paper idea), prompts, and implementation decisions were directed by the authors, who take full responsibility for the accuracy and integrity of the manuscript.

\bibliography{quantum}

\appendix

\setcounter{theorem}{0}

\section{Householder reflections}\label{ap:householder_reflection}
In this appendix, we collect the properties of Majorana vectors and their associated Householder reflections that will be used in the proof of Theorem~\ref{th-ap:fermionic-hierarchy}.

For any vector $\vec{a}\in\mathbb{R}^{2n}$, we define the associated Majorana vector as
\begin{equation}
    c(\vec{a}):=\sum_{j=1}^{2n} a_j c_j\,.
\end{equation}
The canonical anti-commutation relations imply the identity
\begin{align}\label{eq:majorana-vector-car}
    \{c(\vec{a}),c(\vec{b})\}  &=
    \sum_{j,k}a_jb_k \{c_j,c_k\} = 2\sum_{j,k}a_jb_k\delta_{jk}\id \nonumber \\
    &= 2\sum_j a_jb_j\,\id= 2\,\vec{a}^T\vec{b}\,\id\, ,
\end{align}
for all $\vec{a},\vec{b}\in\mathbb{R}^{2n}$.
Moreover, since $\vec{a}$ is real and each $c_j$ is Hermitian, $c(\vec{a})^\dagger=c(\vec{a})$.
Since it follows from Eq.~\eqref{eq:majorana-vector-car} that $c(\vec{a})^2 = \|\vec{a}\|_2^2 \id$, we find that whenever $\|\vec{a}\|_2=1$, the operator $c(\vec{a})$ is also unitary (i.e., $  c(\vec{a})^{-1}=c(\vec{a})$). 
When this is the case, we can determine its adjoint action on an arbitrary Majorana vector $c(\vb)$ as follows. Rearranging Eq.~\eqref{eq:majorana-vector-car}, we have
\begin{equation}
    c(\va)c(\vb)  = 2(\va^T \vb)\id-c(\vb)c(\va)\,.
\end{equation}
Multiplying on the right by $c(\va)$ yields
\begin{align}
    c(\va)c(\vb)c(\va) &= 2(\va^T \vb)c(\va)-c(\vb)c(\va)^2  \nonumber\\
    &= 2(\va^T \vb)c(\va)-c(\vb)  \nonumber \\
    &= c\left(2(\va^T\vb)\va-\vb\right)\nonumber\\
    &= c\left((2\va\va^T-\id)\vb \right)\,.
\end{align}
Using the notation $H_{\va}:=2\va\va^T-\id$,
we obtain
\begin{equation}
    c(\va)c(\vb)c(\va) = c\left(H_{\va}\vb\right)\,.
\label{eq:householder-expanded}
\end{equation}

The geometric meaning of $H_{\va}$ is immediate. Decomposing $\vb$ into parallel and orthogonal components to $\va$, i.e.,
\begin{equation}
    \vb=\vb_\parallel+\vb_\perp\,, \qquad
    \vb_\parallel=(\va^T\vb)\va\,, \qquad
    \va^T\vb_\perp=0\,,
\end{equation}
we find
\begin{align}
    H_{\va} \vb &= 2\va \va^T \vb_\parallel +2\va \va^T \vb_\perp - \vb_\parallel-\vb_\perp\nonumber \\
    & = \vb_\parallel-\vb_\perp\,,
\end{align}
where we used $\va^T\vb_\perp = 0$ and $2\va \va^T \vb_\parallel =2\va \va^T \vb = 2 \vb_\parallel$. 
Thus, $H_{\va}$ fixes the direction $\va$ and reverses every direction orthogonal to it,
\begin{equation}
    H_{\va}\va=\va\,,  \qquad
    H_{\va}\vec{v}=-\vec{v}
    \quad\text{for all }\vec{v}\perp \va\,.
\end{equation}
It is therefore an orthogonal reflection about the line spanned by $\va$. In particular, it holds that
\begin{equation}
    H_{\va}^T=H_{\va}\,, \qquad
    H_{\va}^2=\id\,, \qquad
    \det \left(H_{\va}\right)=-1\,.
\end{equation}
The last equality follows because $H_{\va}$ has eigenvalue $+1$ along $\operatorname{span}(\va)$, and eigenvalue $-1$ on the $(2n-1)$-dimensional orthogonal complement.

Notice that if $R(U)$ denotes the orthogonal transformation induced by a unitary  $U$ through
\begin{equation}
    Uc(\vb)U^\dagger= \sum _{i,j = 1}^{2n} R(U)_{ji}b_i c_j = c\left(R(U)\vb\right)\,,
\end{equation}
then Eq.~\eqref{eq:householder-expanded} gives~\footnote{The convention used here differs by an overall sign from the standard  Householder reflection $\id-2\va\va^T$. The latter flips the direction $\va$ and fixes $\va_\perp$, whereas $H_{\va}$ fixes $\va$ and flips $\va_\perp$.}
\begin{equation} \label{eq:Haussholder}
    R(c(\va))=H_{\va}=2\va \va^T-\id\,.
\end{equation}

\section{Proof of Theorem 1}
\label{app:hierarchy-characterization}

We here prove Theorem~\ref{th:fermionic-hierarchy}, that we restate for convenience.

\begin{theorem} \label{th-ap:fermionic-hierarchy}
       A generalized matchgate unitary $U$ belongs to $\CC_k^{\rm FF}$, for $k\geq 2$, if and only if  there exist generalized matchgate-Clifford unitaries $C_R$ and $C_L$ such that 
    \begin{equation} \label{eq-ap:hierarchy-unitaries}
        U = C_L \left(\bigotimes_{q=1}^n R^z_q\left(\frac{m_q \pi}{2^{k-1}}\right) \right) C_R\,,
    \end{equation}
    with $m_q\in\mathbb{Z}$. 
\end{theorem}

\begin{proof}

The proof consists of two steps. The first one is to prove the sufficient condition, meaning that every unitary in Eq.~\eqref{eq-ap:hierarchy-unitaries} indeed belongs to the free-fermionic Clifford hierarchy $\CC^{\rm FF}_k$ (we include this step for completeness). The second step concerns the reverse direction of the implication, i.e., showing that every gate that belongs to $\CC^{\rm FF} _k$ can be expressed in this normal form. We refer to it as the necessary condition.

Let us start with the sufficient condition.  We prove it by induction on $k$. 
The base case is $k=2$, for which the unitary $R_q^z \left(\frac{m_q \pi}{2}\right)$ is a rotation by an integer multiple of $\frac{\pi}{2}$ and hence a Clifford operation. 
Therefore, all gates in Eq.~\eqref{eq-ap:hierarchy-unitaries} with $k=2$ belong to $\CC^{\rm FF}_2$. 

Now, we assume that the claim holds at $k-1$ and study the case $k$. It is enough to consider the central block
\begin{equation}\label{eq:central_block}
\begin{aligned}
    D_k:& = \bigotimes_{q=1}^n R^z_q\left(\frac{m_q \pi}{2^{k-1}}\right) \\ 
    &=\prod_{q=1}^n
\exp\left(
\frac{m_q\pi}{2^k}c_{2q-1}c_{2q}
\right)\,,
\end{aligned}
\end{equation}
where we used that $Z_q = -i c_{2q-1}c_{2q}$, since left and right multiplication by matchgate-Cliffords  preserve every hierarchy level (see Eq.~\eqref{eq:Clifford-invariance}).

To prove that $D_k\in \CC^{\rm FF}_k$, we need to show that $D_k P D_k^\dagger \in \CC^{\rm FF}_{k-1}$ for every Pauli $P\in\PC_n$. For each pair of Majoranas $c_{2q-1}, \,c_{2q}$ in Eq.~\eqref{eq:central_block}, a minimal expansion of $P$ as a product of Majoranas (and a phase) contains either $i)$ neither Majorana, $ii)$ both Majoranas, or $iii)$ exactly one Majorana.

Denoting the rotation angles as
\begin{equation}\label{eq:angle_def}
    \theta_{q} := \frac{m_q\pi }{2^{k-1}}\,,
\end{equation}
it is easy to see that in cases $i)$ and $ii)$, we have $R_q^z(\theta_q) P R_q^z(\theta_q)^\dagger = P $, since $[P, c_{2q-1}c_{2q}] = 0$. 
It follows that $P\in  \CC^{\rm FF}_{k-1}$, since $P\in\CC_1^{\rm FF}$ and the hierarchy levels are nested (see Eq.~\eqref{eq:nested-hierarchy}).

Case $iii)$ on the contrary produces a nontrivial transformation. Let us consider, without loss of generality,  $P = \omega c_{2q-1}P_0$, with $\omega \in \{\pm 1, \pm i \}$ and $P_0$ a product of Majoranas that does not contain $c_{2q-1}$ nor $c_{2q}$. Now we compute 
\begin{align}
    &R_q^z(\theta_q) P R_q^z(\theta_q)^\dagger \nonumber\\&=\omega \left(R_q^z(\theta_q) c_{2q-1} R_q^z(\theta_q)^\dagger \right) \left( R_q^z(\theta_q) P_0 R_q^z(\theta_q)^\dagger \right) \nonumber \\ &=\omega R_q^z(\theta_q) c_{2q-1} R_q^z(\theta_q)^\dagger  P_0\,,
    \label{eq:conjugation_P}
\end{align}
where we inserted the identity operator between the Majorana factors and used that $[R_q^z(\theta_q), P_0] =0$. Moreover, since $(c_{2q-1}c_{2q})^2 = -\id^{\otimes n} $, 
\begin{equation}
\begin{aligned}
R_q^z(\theta_q)
&=e^{\frac{\theta_q}{2}c_{2q-1}c_{2q}}
\\&=\cos\left(\frac{\theta_q}{2}\right)\id^{\otimes n}
+\sin\left(\frac{\theta_q}{2}\right)c_{2q-1}c_{2q}\,,
\end{aligned}
\end{equation}
and we obtain 
\begin{align}
&R_q^z(\theta_q)c_{2q-1}R_q^z(\theta_q)^\dagger
\nonumber\\
&=
\left(\cos^2\frac{\theta_q}{2}
-\sin^2\frac{\theta_q}{2}\right)c_{2q-1}
-2\sin\frac{\theta_q}{2}
\cos\frac{\theta_q}{2}c_{2q}
\nonumber\\
&=
\cos\theta_q\,c_{2q-1}
-\sin\theta_q\,c_{2q}
\nonumber\\
&=
c_{2q-1}e^{-\theta_q c_{2q-1}c_{2q}}\,,
\label{eq:conjugate_c2q}
\end{align}
where we have used the anti-commutation of Majoranas and the trigonometric identities $\cos^2 x-\sin^2 x=\cos(2x)$ and $2\sin x\cos x=\sin(2x)$. 

Similarly, we obtain 
\begin{equation}
    R_q^z(\theta_q) c_{2q} R_q^z(\theta_q)^\dagger = c_{2q}e^{-\theta_q c_{2q-1}c_{2q}}\,.
\end{equation}

Substituting Eq.~\eqref{eq:conjugate_c2q} into Eq.~\eqref{eq:conjugation_P} gives
\begin{align}
    R_q^z(\theta_q) P R_q^z(\theta_q)^\dagger  &= \omega c_{2q-1}e^{-\theta_q c_{2q-1}c_{2q}} P_0 \nonumber \\ &= P e^{-\theta_q c_{2q-1}c_{2q}}\,.
\end{align}

Applying all rotations in $D_k$, we therefore obtain
\begin{equation}
     D_k P D_k^\dagger = P \prod_{q\in S(P)} e^{-\theta_{q} c_{2q-1}c_{2q}}\,,
\end{equation}
where we defined 
\begin{equation}
    S(P):=
    \left\{
    q :
    P \text{ contains exactly one }
    c_{2q-1}\text{ or }c_{2q}\text{ factor}
    \right\}\,.\nonumber
\end{equation}
Moreover, using Eq.~\eqref{eq:angle_def},
\begin{equation}
    e^{-\theta_q c_{2q-1}c_{2q}}
    =
    R_q^z(-2\theta_q)
    =
    R_q^z\left(
    -\frac{m_q\pi}{2^{k-2}}
    \right)\,.
\end{equation}
Applying this to all rotations gives 
\begin{equation}
    \prod_{q\in S(P)}
    e^{-\theta_q c_{2q-1}c_{2q}}
    =
    \prod_{q\in S(P)}
    R_q^z\left(
    -\frac{m_q\pi}{2^{k-2}}
    \right)\,.
\end{equation}
The right-hand side is precisely a central block of the same form as $D_k$, but with angles corresponding to level $k-1$. Hence, by the induction hypothesis,
\begin{equation}
    \prod_{q\in S(P)}
    R_q^z\left(
    -\frac{m_q\pi}{2^{k-2}}
    \right)
    \in \CC^{\rm FF}_{k-1}\,.
\end{equation}
Since $P$ is a Pauli operator, left multiplication by $P$ preserves
$\mathcal{C}_{k-1}$. Moreover, both $P$  (potentially up to an irrelevant global phase) and the above product are
generalized matchgates, and therefore their product remains in
$\mathcal{C}_{k-1}^{\rm FF}$. Hence,
\begin{equation}
    D_k P D_k^\dagger \in \mathcal{C}_{k-1}^{\rm FF}\,,
\end{equation}
for every Pauli $P$, which implies that $D_k \in \mathcal{C}_k^{\rm FF}$.

It remains to prove that every gate in the free-fermionic Clifford hierarchy has the normal form structure. We again proceed by induction on $k$. 

For the base case $k = 2$, the rotation angles satisfy $\theta_q \in \frac \pi 2 \mathbb Z$, which make $D_2$ a Clifford unitary, and hence it follows that every $U\in \CC_2^{\rm FF}$ can always be written as in Eq.~\eqref{eq-ap:hierarchy-unitaries}.

Now, we assume that the statement holds at level $k-1$, and consider $U\in \CC_k^{\rm FF} $, i.e.,
\begin{equation} \label{eq-ap:majorana-vector-hierarchy}
    U c_j U^\dagger = c(\va_j) = \sum _{p=1}^{2n}(\vec a_j)_p c_p\in \CC^{\rm FF} _{k-1}\,,
\end{equation}
where $c(\va_j)$ is the Majorana vector associated to $\va_j$ (see Appendix~\ref{ap:householder_reflection}). Comparing the second equality with the definition of the Majorana transfer matrix, we identify $R(U)_{pj}=(\vec a_j)_p$. Thus, $\vec a_j$ is the $j$-th column of $R(U)$.
Since $R(U)\in \mathbb O(2n)$, its columns satisfy the normalization condition $\|\va_j\|_2^2=1$.

By the induction hypothesis, the unitary \(c(\vec a_j)\) admits the normal form
\begin{equation}\label{eq:c_aj_normal_form}
    c(\vec a_j)
=
C_L\left(
\bigotimes_{q=1}^n
R_q^z\left(\frac{m_q\pi}{2^{k-2}}\right)
\right)C_R\,.
\end{equation}
The transfer matrix of $ c(\va_j)$ is the Householder
reflection $R(c(\va_j)) = H_{\va_j}=2\va_j\va_j^{\mathsf T}-\id$, as derived in Eq.~\eqref{eq:Haussholder}. Equivalently, Eq.~\eqref{eq:c_aj_normal_form} can be re-expressed as an $\OBB(2n)$ matrix as (see e.g., Ref.~\cite{braccia2025optimal})
\begin{equation}\label{eq:H_a_k-2}
H_{\vec a_j} = P_L \left(
\bigoplus_{q=1}^n
Q\left(\frac{m_q\pi}{2^{k-2}}\right)
\right) P_R\,,
\end{equation}
where $P_L$, $P_R$ are signed permutation matrices corresponding to the generalized matchgate-Clifford unitaries $C_L$ and $C_R$, respectively, and 
\begin{equation}\label{eq:Q_def}
    Q(\alpha) :=
    \begin{pmatrix}
        \cos(\alpha) & \sin(\alpha) \\
        -\sin(\alpha) & \cos(\alpha)
    \end{pmatrix}\,.
\end{equation}

Each such $2\times 2$ rotation in the central block has at most two non-zero entries per row. Moreover, left or right multiplication by a signed permutation matrix only permutes rows or columns and changes their signs, so $H_{\va_j}$ has support in at most two entries for each row.

Using this information, we prove the following lemma to bound the support of $\va_j$ in Eq.~\eqref{eq-ap:majorana-vector-hierarchy}. 
\begin{lemma}\label{lem:support_aj}
    Let $\va\in \mathbb R^{2n}$ with $\|\va\|_2 = 1$. If every row of $H_{\va} = 2\va \va^T- \id$ has support at most two, then $|\supp(\va)|\le 2$.
\end{lemma}
\begin{proof}
Let $s:=|\supp(\va)|$.
    If $i\in \supp(\va)$, then row $i$ in $H_{\va}$ has nonzero off-diagonal entries $2a_i a_p$ for all $p\in \supp(\va)\setminus\{i\}$. 
    
    First we consider $s\geq 4$ and prove by contradiction that it cannot happen. Indeed, if this was the case, then there would exist at least three nonzero terms: $2a_ia_{p_1}, 2a_ia_{p_2}, 2a_ia_{p_3}$. However, this would imply that the support of at least one row of $H_{\va}$ is greater than two, which contradicts the assumption in the lemma. 

    We need to discard the case $s = 3$. Let us assume without loss of generality that the nonzero entries are $a_1, a_2, a_3\neq 0$. Then the first row of $H_{\va} $ has elements $2a_1^2- 1$, $2a_1a_2$ and $2a_1 a_3$, and similarly for the second and third rows. Since the support of $H_{\va}$ is bounded by two, the diagonal terms must vanish,
    \begin{equation}
        2a_i^2 - 1 = 0 \,,
    \end{equation}
    for $i \in \{1,2,3\}$, which implies $a_i^2 = 1/2$. However, this contradicts the normalization condition, namely, $a_1^2+a_2^2+a_3^2 = 1 \neq \frac 32$.
    
    We therefore conclude that $s\leq 2$.

\end{proof}

If $\va_j$ has support $1$, it is a signed basis vector, $\va_j = \pm \vec e_p$.  If instead it has support $2$, normalization implies that these entries can be parametrized as $(\cos\phi,\sin\phi)$ for some $\phi$. Hence, on this support the Householder reflection takes the form  
\begin{align}
H_{\vec a_j}\big|_{\mathrm{supp}(\va_j)}&= \begin{pmatrix}
    \cos^2(\phi) - \sin^2(\phi) & 2 \cos(\phi)\sin(\phi) \\ 2 \cos(\phi)\sin(\phi) & \sin^2(\phi) - \cos^2(\phi)
\end{pmatrix}\nonumber\\ &=\begin{pmatrix}\cos2\phi&\sin2\phi\\\sin2\phi&-\cos2\phi\end{pmatrix}\,,
\end{align}
and we can write
\begin{equation}
   H_{\vec a_j}\big|_{\mathrm{supp}(\va_j)}    =
    \begin{pmatrix}
        1 & 0 \\
        0 & -1
    \end{pmatrix}
    Q(2\phi)\,.
    \label{eq:angle-doubling}
\end{equation}

By the induction hypothesis at level $k-1$, the Householder matrix admits a decomposition into $R^z$ rotations with angles $\theta_q\in\frac{\pi}{2^{k-2}}\mathbb Z$, up to left and right multiplication by signed permutation matrices, as in Eq.~\eqref{eq:H_a_k-2}.
The first factor in Eq.~\eqref{eq:angle-doubling} is a signed permutation matrix and can therefore be absorbed into the matchgate-Clifford dressing, while the angle $2\phi$ must satisfy
\begin{equation}
    2\phi=\pm\theta_q+\ell\frac{\pi}{2}\,,
    \qquad \ell\in\mathbb Z\,,
\end{equation}
for some $q$, where the factor $\pi/2$ accounts for possible signed permutations. Using the explicit form of $\theta_q$ we write
\begin{equation}
    2\phi =(\pm m_q+\ell\,2^{k-3})
\frac{\pi}{2^{k-2}}\,.
\end{equation}
Therefore, for $k\geq3$,
\begin{equation}
    2\phi\in
    \frac{\pi}{2^{k-2}}\mathbb Z\,,
\end{equation}
and hence
\begin{equation}
    \phi\in
    \frac{\pi}{2^{k-1}}\mathbb Z\,.
    \label{eq:angle-halving}
\end{equation}
Thus, we conclude that every column of $R(U)$ has support one or two, and every column with two-dimensional support has entries $(\cos\phi,\sin\phi)$ with angle $\phi\in\frac{\pi}{2^{k-1}}\mathbb{Z}$.

Next, we need to show that these columns globally organize into a direct sum of blocks of size at most  $2\times 2$. 

\begin{lemma}\label{le:right_left_perm}
Let $R(U)\in \mathbb O(2n)$ be an orthogonal matrix such that every column has
support at most two. Then there exist permutation matrices $P_L$ and
$P_R$ such that
\begin{equation}
    P_L R(U) P_R
\end{equation}
is a direct sum of $1\times1$  and $2\times2$
orthogonal blocks.
\end{lemma}
\begin{proof}
    Let $\va_i$ and $\va_p$ be two different columns of $R(U)$. From orthogonality, we have
    \begin{equation}
        \va_i^T \va_p = 0\,.
    \end{equation}
    Since both columns have support at most two, it follows that either $\mathrm{supp}(\va_i) \cap \mathrm{supp}(\va_p)= \emptyset$ or $\mathrm{supp}(\va_i) = \mathrm{supp}(\va_p)$. In the latter case, there cannot be a third column sharing this support as well, since three mutually orthogonal nonzero vectors cannot coexist in a two-dimensional subspace. Moreover, if a column has support two, there must be another column sharing its exact same support, since each entry has magnitude smaller than one, and rows must be normalized.

    We can thus choose a permutation matrix $P_R$ that groups columns with identical supports, and subsequently a permutation matrix $P_L$ that groups the corresponding rows to obtain the desired direct sum of $1\times1$  and $2\times2$ blocks.
\end{proof}

Since all $2\times 2$ blocks in $\mathbb{O}(2)$ can be written as either $Q(\phi)$ or $DQ(\phi)$, with $D=\operatorname{diag}(1,-1)$ a reflection, we can absorb all such reflection factors into the permutation matrices. Similarly, the $1\times1$ blocks can be paired to form $2\times2$ identity blocks upon absorbing their signs into the permutation matrices. Hence, we obtain
\begin{equation}
    R(U)=P_L \left(\bigoplus_{q=1}^{n}Q(\phi_q)\right) P_R\,,\qquad
    \phi_q\in\frac{\pi}{2^{k-1}}\mathbb Z\,,
\end{equation}
where $P_L$ and $P_R$ are signed permutation matrices, and trivial blocks have  $\phi_q=0$.

Finally, since every signed permutation matrix is the transfer matrix of a generalized matchgate-Clifford unitary, and each block $Q(\phi_q)$ corresponds to an $R_q^z(\phi_q)$ rotation (see e.g., Ref.~\cite{braccia2025optimal}), lifting the above decomposition to the unitary representation yields Eq.~\eqref{eq-ap:hierarchy-unitaries}, up to a global phase that can be absorbed into the Clifford factors. This proves the necessary condition and completes the proof.

\end{proof}

\section{Proof of Theorem 2}
\label{ap:particle-preserving}

Let us now prove Theorem~\ref{th:particle-preserving}. 

\begin{theorem}
A particle-preserving matchgate unitary $U$ belongs to $\mathcal{C}_k^{\mathrm{FF}}$, for $k \geq 2$, if and only if there exist particle-preserving matchgate-Clifford unitaries $C_L^{\mathrm{PP}}$ and $C_R^{\mathrm{PP}}$ such that
\begin{equation*}
    U = C_L^{\mathrm{PP}}
    \left(
        \bigotimes_{q=1}^{r}
        R_{2q-1,2q}^{xy-yx}\left(\frac{m_q\pi}{2^{k-1}}\right)
        \bigotimes_{q=2r+1}^{n}
        R_q^z\left(\frac{m_q\pi}{2^{k-1}}\right)
    \right)
    C_R^{\mathrm{PP}},
\end{equation*}
with $m_q \in \mathbb{Z}$ and $0 \leq r \leq \lfloor n/2 \rfloor$.
\end{theorem}

\begin{proof}
We first prove the necessary condition. Let $U$ be a
particle-preserving matchgate unitary belonging to
$\mathcal{C}_k^{\rm FF}$. By Theorem~\ref{th:fermionic-hierarchy}, its Majorana
transfer matrix $R(U)$ is a direct sum of $1\times 1$ and
$2\times 2$ orthogonal blocks, up to left and right
permutations.

Furthermore, since $U$ preserves the particle number,
its Majorana transfer matrix satisfies
\begin{equation} \label{eq:omega-commutation}
    R(U)\Omega R(U)^T = \Omega \quad\!\Longleftrightarrow \quad\! R(U)\Omega = \Omega R(U) \,,
\end{equation}
where 
\begin{equation}
    \Omega = \id_n \otimes iY = \bigoplus_{q=1}^n \begin{pmatrix}
        0 & 1 \\ -1 & 0
    \end{pmatrix}\,.
\end{equation}
Using the orthogonality of $\Omega$ (i.e., $\Omega^{-1}=\Omega^T=-\Omega$), we can equivalently write
\begin{equation} \label{eq-ap:symplectic-condition}
    \Omega R(U)\Omega^T=R(U)\,.
\end{equation}

Notice that $\Omega$ is a signed permutation matrix
that exchanges the two Majorana operators associated
with each fermionic mode. More specifically, let
$\sigma$ be the underlying permutation, defined by
\begin{equation}
    \sigma(2q-1)=2q\,, \qquad
    \sigma(2q)=2q-1\,.
\end{equation}
Using Eq.~\eqref{eq-ap:symplectic-condition}, we have
\begin{equation}
    |R(U)_{jp}| = |R(U)_{\sigma(j)\sigma(p)}|\,.
\end{equation}

Let $\vec b_j^T$ denote the $j$-th row of $R(U)$.
We can now distinguish the following cases depending on the support of these rows.

\begin{enumerate}[i)]
    \item Let $\vb_j^T$ be a row with support one, i.e.,
    $\supp(\vb_j)=\{i\}$. By the symplectic constraint,
    we have
    \begin{equation}
        \supp(\vb_{\sigma(j)})=\{\sigma(i)\}\,,
    \end{equation}
    for row $\vb_{\sigma(j)}^T$. Since $R(U)$ is orthogonal, no other row can have
    support on columns $i$ and $\sigma(i)$. We can therefore obtain a $2\times 2$ block by acting on the left and right with permutation matrices $P_L$ and $P_R$. Moreover, since rows $j$  and $\sigma(j)$  correspond to the same fermionic mode and are therefore contiguous (and similarly for the columns $i$ and $\sigma(i)$), the permutation matrices $P_L$ and $P_R$ need only permute fermionic modes. Hence, $P_L$ and $P_R$ correspond to particle-preserving matchgate-Clifford unitaries.

    By orthogonality, the resulting block $B$ has two nonzero entries in $\{+1,-1\}$, and therefore can take one of the two forms
\begin{equation}
    B=
    \begin{pmatrix}
        \pm1 & 0 \\
        0 & \pm1
    \end{pmatrix}
    \quad\text{or}\quad
    B=
    \begin{pmatrix}
        0 & \pm1 \\
        \pm1 & 0
    \end{pmatrix}\,,
\end{equation}
where the signs are independent. However, since
$P_L$ and $P_R$ preserve the symplectic structure of $R(U)$, the block must satisfy
\begin{equation} \label{eq:symplectic-block}
    BiYB^T=iY\,,
\end{equation}
which implies $\det(B)=1$. Hence, the only allowed
blocks are
\begin{equation}
    B\in
    \left\{
        \pm\begin{pmatrix}
            1 & 0 \\
            0 & 1
        \end{pmatrix}\,,
        \pm\begin{pmatrix}
            0 & 1 \\
            -1 & 0
        \end{pmatrix}
    \right\}.
\end{equation}
These are precisely rotations $Q(\phi)$ with
$\phi\in\frac{\pi}{2}\mathbb{Z}$, which correspond
to Clifford $R^z$ rotations.

    \item Let $\vb_j^T$ be a row with support two, i.e.,
    $\supp(\vb_j)=\{i,p\}$. By the symplectic constraint,
    we have
    \begin{equation}
        \supp(\vb_{\sigma(j)})
        =\{\sigma(i),\sigma(p)\}\,,
    \end{equation}
    for row $\vb_{\sigma(j)}^T$.  We distinguish two possibilities. First, if $p=\sigma(i)$, then
    \begin{equation}
        \supp(\vb_j)=\supp(\vb_{\sigma(j)})
        =\{i,\sigma(i)\}\,.
    \end{equation}
    Since these two rows are orthonormal, no other row can have support on columns $i$ and $\sigma(i)$. Hence, we can extract a $2\times2$ orthogonal block $B$ by permuting the fermionic modes as we did before.

    By orthogonality, the resulting block $B$ can be expressed as 
\begin{equation*}
    \qquad B=
    \begin{pmatrix}
        \cos\phi & \sin\phi \\
        -\sin\phi & \cos\phi
    \end{pmatrix}
    \;\;\text{or}\;\;
    B=
    \begin{pmatrix}
        \cos\phi & \sin\phi \\
        \sin\phi & -\cos\phi
    \end{pmatrix}\,,
\end{equation*}
where $\phi\in\frac{\pi}{2^{k-1}}\mathbb{Z}$ by
Theorem~\ref{th:fermionic-hierarchy}. However, since the mode permutations preserve the symplectic structure, the block must again satisfy Eq.~\eqref{eq:symplectic-block}, which implies $\det(B)=1$.
Hence, only the first form is allowed, corresponding
to a rotation $Q(\phi)$ and thus to an $R^z$
rotation with a dyadic angle.

    Second, if instead $p\neq\sigma(i)$, then
    \begin{equation}
        \supp(\vb_j)\cap\supp(\vb_{\sigma(j)})      =\emptyset\,.
    \end{equation}
    From orthogonality and the
    fact that every row has support at most two,
    there must exist another row $\vb_\ell$ such that
    \begin{equation}
        \supp(\vb_j)=\supp(\vb_\ell)=\{i,p\}\,.
    \end{equation}
    By the symplectic constraint, we also have
    \begin{equation}
        \qquad\supp(\vb_{\sigma(j)})
        =\supp(\vb_{\sigma(\ell)})
        =\{\sigma(i),\sigma(p)\}\,.
    \end{equation}
    These four rows have support on four columns,
    and by orthogonality, no other row can have
    support on these columns. Moreover, both the
    row and column supports correspond to the
    Majoranas of two fermionic modes. Hence, by
    permuting the fermionic modes, we can extract
    a $4\times4$ orthogonal block.

    By exchanging (if necessary) the
    Majoranas within each fermionic mode using
    $R^z\left(\pi/2\right)$ rotations, we can always arrange the block to have the form
    \begin{equation}
        B=\begin{pmatrix}
            a & 0 & b & 0 \\
            0 & a' & 0 & b' \\
            c & 0 & d & 0 \\
            0 & c' & 0 & d'
        \end{pmatrix}\,.
    \end{equation}
Imposing the symplectic constraint in Eq.~\eqref{eq:omega-commutation}, which translates to $B(\id\otimes i Y)=(\id\otimes iY) B$ on the $4\times4$ block,  we obtain
\begin{equation}
    \begin{pmatrix}
        0 & a & 0 & b \\
        -a' & 0 & -b' & 0 \\
        0 & c & 0 & d \\
        -c' & 0 & -d' & 0
    \end{pmatrix}
    =
    \begin{pmatrix}
        0 & a' & 0 & b' \\
        -a & 0 & -b & 0 \\
        0 & c' & 0 & d' \\
        -c & 0 & -d & 0
    \end{pmatrix}\,,
\end{equation}
from which we find $a=a'$, $b=b'$, $c=c'$ and $d=d'$.
    
    Therefore,
    \begin{equation}
        B=\begin{pmatrix}
            a & b \\
            c & d
        \end{pmatrix}
        \otimes\id
        = \widetilde B\otimes\id\,,
    \end{equation}
    with $\widetilde B\in\mathbb{O}(2)$. If $\det(\tilde B)=-1$,
    we can multiply the block by
    $D\otimes\id$, with $D=\operatorname{diag}(1,-1)$, which corresponds to an $R^z$
    rotation by $\pi$ on one of the two modes.
    Hence, the resulting block can be expressed
    as $Q(\phi)\otimes\id$.
\end{enumerate}

Notice that in each of the above cases we extract
a block corresponding to either one or two fermionic
modes, while the remaining matrix is still orthogonal
and symplectic. We can therefore iterate the
procedure until all fermionic modes have been
accounted for. 
By permuting the fermionic modes so that the $4\times4$ blocks appear first, we obtain
\begin{equation}
    R(U)=P_L^{\rm PP}
    \left(
        \bigoplus_{q=1}^{r}
        \left(Q(\phi_q)\otimes\id\right)
        \bigoplus_{q=2r+1}^{n}Q(\phi_q)
    \right)
    P_R^{\rm PP}\,,
\end{equation}
with $0\leq r\leq\lfloor n/2\rfloor$ and $ \phi_q\in\frac{\pi}{2^{k-1}}\mathbb{Z}$.

Finally, each $2\times2$ block $Q(\phi_q)$ lifts
to an $R_q^z(\phi_q)$ rotation, whereas each
$4\times4$ block $Q(\phi_q)\otimes\id$
lifts to an $R_{2q-1,2q}^{xy-yx}(\phi_q)$
rotation (see e.g., Ref~\cite{braccia2025optimal}). This proves the necessary
condition.

The sufficient condition follows directly from
Theorem~\ref{th:fermionic-hierarchy}, since each $4\times4$ block is a direct sum
of two $2\times2$ rotations $Q(\phi_q)$, up to
a permutation of the Majorana coordinates.
Moreover, all the gates in the normal form are
particle-preserving, which completes the proof.

\end{proof}

\section{Proof of Proposition~\ref{prop:noisy_membership}}
\label{ap:noisy_membership}

In this appendix we prove Proposition~\ref{prop:noisy_membership}, which we here restate for convenience.

\setcounter{proposition}{0}
\begin{proposition}\label{ap-prop:noisy_membership}
Let $Q\in\OBB(2n)$ be the Majorana transfer matrix of a generalized fermionic Gaussian unitary $U$, and suppose that we are given an approximation $\widetilde Q$ satisfying $\|\widetilde Q-Q\|_{\max}\leq\varepsilon$, where $\|A\|_{\max}=\max_{ij}|A_{ij}|$. For $k\geq2$, let
\begin{equation}\label{ap-eq:noisy-precision}
    \varepsilon<\frac{1}{\sqrt{2}}\sin\frac{\pi}{2^k}\,.
\end{equation}
Then, in $\poly(n,k)$ time, we can either certify that $U\notin\CC_k^{\rm FF}$ or return the transfer matrix $Q^*$ of a unitary in $\CC_k^{\rm FF}$ satisfying $\|Q-Q^*\|_{\max}\leq2\varepsilon$. If $U\in\CC_k^{\rm FF}$, the procedure returns $Q^*=Q$.
\end{proposition}

\begin{proof}
We first discuss the case $\varepsilon=0$, i.e., when the transfer matrix $Q$ is provided exactly. By Theorem~\ref{th:fermionic-hierarchy}, if $U\in\CC_k^{\rm FF}$ then $Q$ is a direct sum of $2\times2$ and $1\times1$ blocks, up to signed permutations of the rows and columns (see Appendix~\ref{app:hierarchy-characterization}). We can check this structure by inspecting the support of $Q$, and reject it if it is not of this form. For each $2\times2$ block, it remains to check that its associated rotation angle $\theta_q$ satisfies
\begin{equation}
    \theta_q\in\frac{\pi}{2^{k-1}}\ZBB\,.
\end{equation}
Equivalently, writing $z_q=e^{i\theta_q}$, this condition is $z_q^{\,2^k}=1$. It can be checked using $k$ repeated squarings for each of the at most $n$ nontrivial blocks. Thus, inspecting the transfer matrix and checking the dyadic-angle condition require $\OC(n^2+nk)$ arithmetic operations.

Let us now consider the case $\varepsilon>0$. To keep notation concise, let us denote by $h_k=\pi/2^{k-1}$ the smallest dyadic angle allowed at level $k$ of the hierarchy. Now notice that, again because of Theorem~\ref{th:fermionic-hierarchy}, the smallest possible magnitude of the non-zero entries of every row of the transfer matrix of a unitary in $\CC_k^{\rm FF}$ is $\sin h_k$. Hence, if $U\in\CC_k^{\rm FF}$, the entries of $\widetilde Q$ corresponding to zero entries of $Q$ will have magnitude at most $\varepsilon$, whereas those corresponding to nonzero entries have magnitude at least $\sin h_k-\varepsilon$. Now, since for $k\geq2$,
\begin{equation}
    \varepsilon<\frac{1}{\sqrt{2}}\sin\frac{h_k}{2}
    \leq\frac{\sin h_k}{2}\,,
\end{equation}
these two sets of entries can be distinguished by setting to zero all entries of $\widetilde Q$ with magnitude smaller than $\sin(h_k)/2$. In this way, if $U\in\CC_k^{\rm FF}$, we recover the exact support of $Q$. 

Now, if a row ends up retaining more than two entries we reject the provided $\widetilde Q$, as it cannot belong to the hierarchy.
For the rows where this operation leaves only one retained entry, we round it to $\pm1$ according to its sign. Instead, for every row $i$ with two retained entries at columns $a$ and $b$, we extract the associated angle as
\begin{equation}
    \widetilde\theta=
    \operatorname{atan2}\left(\widetilde Q_{ib},\widetilde Q_{ia}\right)\,,
\end{equation}
and round it to the nearest multiple $mh_k$ of $h_k$, thus setting the two entries to $(\cos(mh_k),\sin(mh_k))$. This recovers the exact angle if $U\in\CC_k^{\rm FF}$. Indeed, notice that the endpoint of the noisy vector $\left(\widetilde Q_{ia},\widetilde Q_{ib}\right)$ lies within a box of side $2\varepsilon$ centered at the endpoint of the corresponding unit vector $\left(Q_{ia},Q_{ib}\right)$ (since every entry has error at most $\varepsilon$). Hence, the angular error is at most $\arcsin\left(\sqrt{2}\varepsilon\right)<h_k/2$, which follows from Eq.~\eqref{ap-eq:noisy-precision}. Finally, since allowed angles are separated by a whole $h_k$, rounding recovers the exact row.

Once the candidate $Q^*$ has been constructed, we reject it if the matrix fails the block structure and orthogonality checks of the exact membership test, or if $\|\widetilde Q-Q^*\|_{\max}>\varepsilon$. Since none of these conditions can occur if $U\in\CC_k^{\rm FF}$, rejection certifies non-membership. Otherwise, by the triangle inequality, we have
\begin{equation}
    \|Q-Q^*\|_{\max}
    \leq\|Q-\widetilde Q\|_{\max}
    +\|\widetilde Q-Q^*\|_{\max}
    \leq2\varepsilon\,.
\end{equation}

Finally, let us discuss the complexity of the procedure. Inspecting the entries of $\widetilde Q$ and checking the distance to $Q^*$ require $\OC\left(n^2\right)$ arithmetic operations, comparisons and elementary function evaluations. For each row, rounding to the nearest allowed angle can be performed using a binary search over the $2^k$ allowed angles, which requires $\OC\left(k\right)$ arithmetic operations and comparisons per row. Checking the block structure of $Q^*$ requires $\OC(n^2)$ comparisons, while orthogonality can be checked within every block in $\OC(n)$ arithmetic operations and comparisons. The dyadic-angle check requires at most $\OC(nk)$ further arithmetic operations and comparisons. Hence, since arithmetic operations, comparisons, and elementary function evaluation can be performed efficiently, the overall complexity of the procedure is $\poly(n,k)$.
\end{proof}

\end{document}